# Gold leads enable a sub-millisecond thermal response in picowatt-sensitive nanomechanical terahertz bolometers

Yuto Amano[1], Hua Li[2], Kazuhiko Hirakawa[1,3], and Ya Zhang[1*]

[1]*Institute of Engineering, Tokyo University of Agriculture and Technology, 2-24-16 Koganei-shi, Tokyo, 184-8588, Japan*

[2]*Shanghai Institute of Microsystem and Information Technology, Chinese Academy of Sciences, Shanghai 200050, China*

[3]*Institute of Industrial Science, University of Tokyo, 4-6-1 Komaba, Meguro-ku, Tokyo 153-8505, Japan*

Terahertz (THz) and infrared spectroscopy and imaging call for detectors that can resolve weak signals at high acquisition rates. Sensitive bolometers based on nanoelectromechanical systems (NEMS), however, typically have thermal time constants of several milliseconds or longer. Here we demonstrate an uncooled, broadband THz bolometer that combines picowatt electrical sensitivity with a sub-millisecond thermal response. The detector uses a 50-nm-thick, doubly clamped silicon nitride (SiN) NEMS beam with an integrated metal-film THz absorber. The fixed ends constrain the ultrathin beam’s axial expansion, making its resonance frequency highly sensitive to photothermal heating. The beam’s low heat capacity favors rapid cooling. The detector exhibits an electrically calibrated noise-equivalent power (NEP) of approximately 1.3 pW/$\sqrt{}$Hz and a thermal time constant of 0.34 ms. A second beam with gold contacts confined to the supports reaches an electrical NEP of 0.71 pW/$\sqrt{}$Hz with a time constant of 2.8 ms. Electrothermal modeling identifies heat conduction through gold leads extending from the supports onto the suspended beam as the origin of the sub-millisecond thermal response and shows that the simple metal layout controls the balance between sensitivity and speed without changing the beam dimensions. Optical characterization using a Fourier-transform infrared spectrometer gives a spectral response covering 1-260 THz, demonstrating the potential of the proposed devices for ultra-broadband, ultra-sensitive and fast THz sensing applications.

Email: zhangya@go.tuat.ac.jp

# Introduction

Sensitive detection of terahertz (THz) radiation underpins spectroscopy, imaging and nondestructive inspection[1–3]. These applications motivate uncooled detectors that combine high sensitivity, rapid response and broad spectral coverage. Resonant detectors based on micro/nanoelectromechanical systems (MEMS/NEMS) offer a thermomechanical approach: absorbed radiation heats a suspended resonator, changes its internal stress and shifts its resonance frequency. High mechanical quality(Q)-factors support precise frequency readout, while small thermal masses favor rapid thermal response. Resonant MEMS/NEMS detectors have been developed using GaAs[4–7], silicon (Si)[8, 9], silicon nitride (SiN)[10–17], $LiNbO_3$[18], ultrathin Au films[19], and black phosphorus[20]. Nonlinear operation[21, 22] and buckling effects[23, 24] provide additional routes to enhanced thermal responsivity. Across these platforms, detector performance depends on both the response to absorbed power and the frequency noise over the required modulation-frequency range[17, 25].

SiN is particularly attractive for sensitive thermomechanical detection because its low thermal conductivity supports thermal isolation, while its high Young's modulus and achievable mechanical quality factors support good frequency readout. SiN string and trampoline bolometers reach noise-equivalent powers (NEPs) from below 1 pW/$\sqrt{}$Hz to ~100 pW/$\sqrt{}$Hz, with thermal time constants of milliseconds or longer[11–14, 26]. GaAs and silicon-on-insulator (SOI) doubly clamped beam bolometers have thermal response times on the order of 0.1 ms and electrical NEPs of tens of pW/$\sqrt{}$Hz[5, 8]. Combining sensitivity near 1 pW/$\sqrt{}$Hz with sub-millisecond thermal relaxation thus remains an important design objective. Reducing thermal conductance increases the temperature rise per unit absorbed power but lengthens the thermal time constant for a given heat capacity[26]. A small thermal mass and efficient conversion of temperature into frequency shift are therefore essential for maintaining high sensitivity when heat removal is accelerated.

We address this objective by combining an ultrathin SiN layer with a doubly clamped beam geometry and patterned metal heat-conduction paths. The fixed anchors constrain axial thermal expansion, efficiently converting a temperature rise into an axial stress change that modulates the resonance frequency[26]. The ultrathin SiN layer limits thermal mass, while its low thermal conductivity and small cross-sectional area restrict heat flow to the anchors. In this geometry, Au leads can strongly modify heat removal. Their connection to the supports therefore offers a means of selecting the thermal response time while retaining the sensitivity provided by the ultrathin beam.

We implement this design using 50-nm-thick SiN beams with integrated 20-nm-thick nichrome (NiCr) absorber/heaters. Under room-temperature operation, the beam with suspended Au leads combines a representative electrical NEP of 1.3 $pW/\sqrt{Hz}$ with a thermal time constant of 0.34 ms. The beam with Au contacts confined to the supports reaches a representative electrical NEP of 0.71 $pW/\sqrt{Hz}$ with a thermal time constant of 2.8 ms. The comparison reveals how metal heat-conduction paths influence the balance between sensitivity and response speed. Fourier-transform infrared (FTIR) measurements with the faster beam demonstrate optical detection from the THz band through the mid-infrared and even into the near-infrared, connecting picowatt electrical sensitivity and sub-millisecond thermal response with broadband optical detection on the same device.

# Results

## Device structure and mechanical resonance

We fabricated SiN NEMS bolometers from 50-nm-thick films deposited by plasma-enhanced chemical vapor deposition (PECVD) on a high-resistivity (>2000 Ω·cm), (100)-oriented Si wafer. The cross sections in Fig. 1a,b show the two metal layouts on SiN beams of identical dimensions. Each device comprises a 120-µm-long, 20-µm-wide doubly clamped beam with a 20-nm-thick NiCr film. The NiCr film serves as a broadband radiation absorber and local electrical heater, while Au electrodes provide electrical contact. We compare the two layouts because the metal layers can provide additional heat-conduction paths from the ultrathin SiN beam to its supports. As seen in the optical micrographs, the Au leads extend onto the suspended beam in device A and terminate on the supports in device B (Fig. 1c,d). NiCr covers half the suspended length in device A and the full suspended length in device B. Device B also carries a small central Au reflector to reduce heating by the readout laser. Fabrication details are provided in Methods.

The setup in Fig. 1e uses independent circuits for the piezoelectric drive and the NiCr heater. We measured the out-of-plane motion of both devices with a laser Doppler vibrometer (LDV) and used a phase-locked loop (PLL) for frequency tracking. The resonance frequency and mechanical quality factor are $f_0$ = 764.9 kHz and Q = 13,300 for device A, and $f_0$ = 861.3 kHz and Q = 9,400 for device B (Fig. 1f,g). Both metallized beams retain well-resolved resonances with quality factors on the order of $10^4$. These resonances provide the basis for comparing heating-induced frequency shifts normalized by each device's unheated resonance frequency.

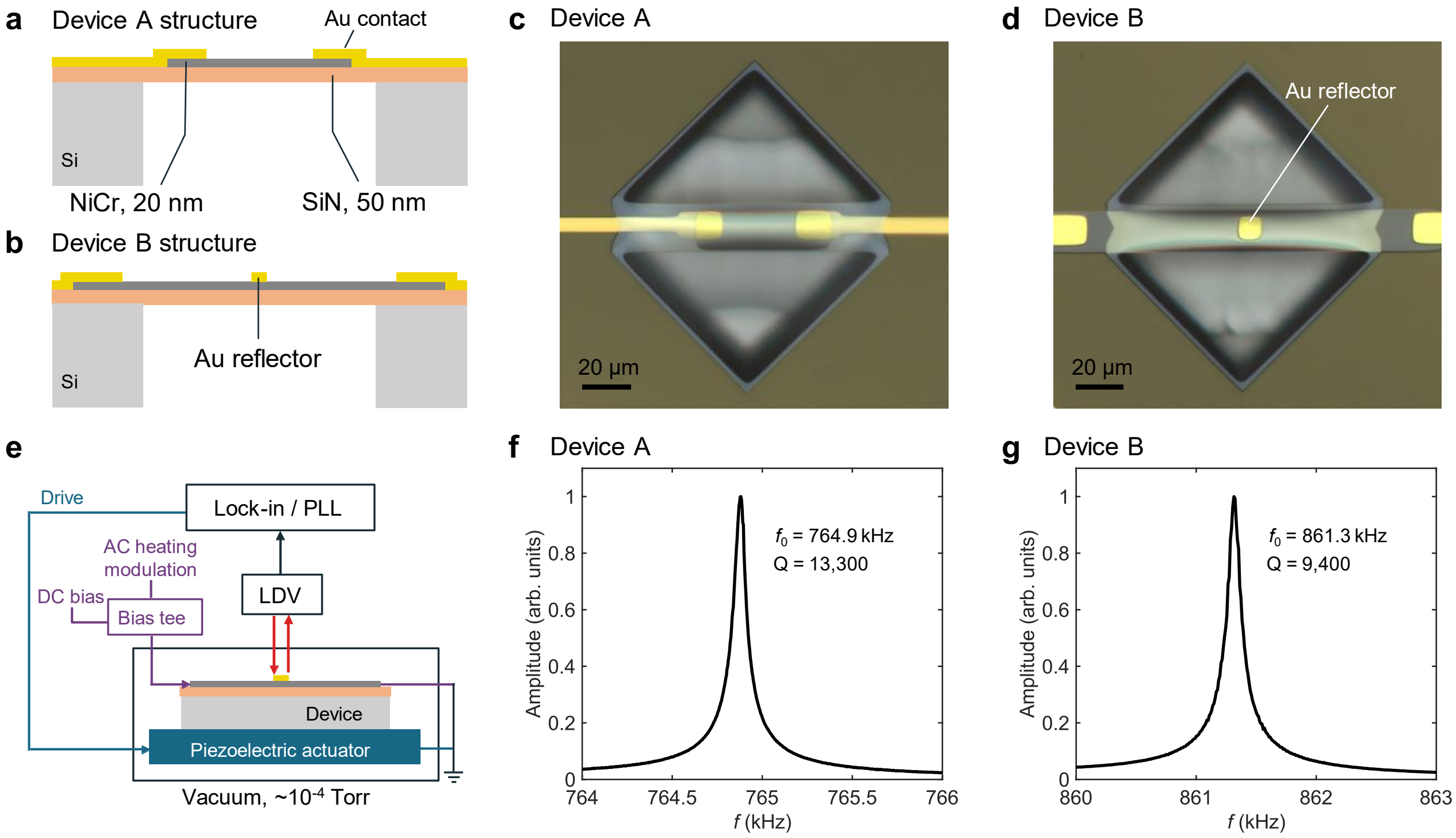

**Fig. 1 Device geometry and mechanical readout. a,b** Cross-sections of devices A and B. **c,d** Optical micrographs of the suspended beams. **e** Independent circuits drive the piezoelectric actuator and heat the NiCr. The LDV measures beam motion. **f,g** Mechanical resonance spectra of devices A and B.

## Thermal responsivity and response time

We applied a DC voltage across the NiCr heater to calibrate the steady-state thermal response. The fractional frequency shifts in Fig. 2 decrease nearly linearly with the Joule power $P$ dissipated in the suspended beam. We obtained $P$ from the applied voltage and heater resistance (Methods) and determined the resonance frequency $f(P)$ from the vibration spectrum at each $P$. For each device, $f_0$ is the resonance frequency when $P = 0$, and $\Delta f = f(P) - f_0$. The magnitude of the slope of $\frac{\Delta f}{f_0}$ versus $P$ defines the static responsivity, $R = \left|\frac{d(\frac{\Delta f}{f_0})}{dP}\right|$. The fits yield 1227 $W^{-1}$ for device A and 5900 $W^{-1}$ for device B, a 4.8-fold difference.

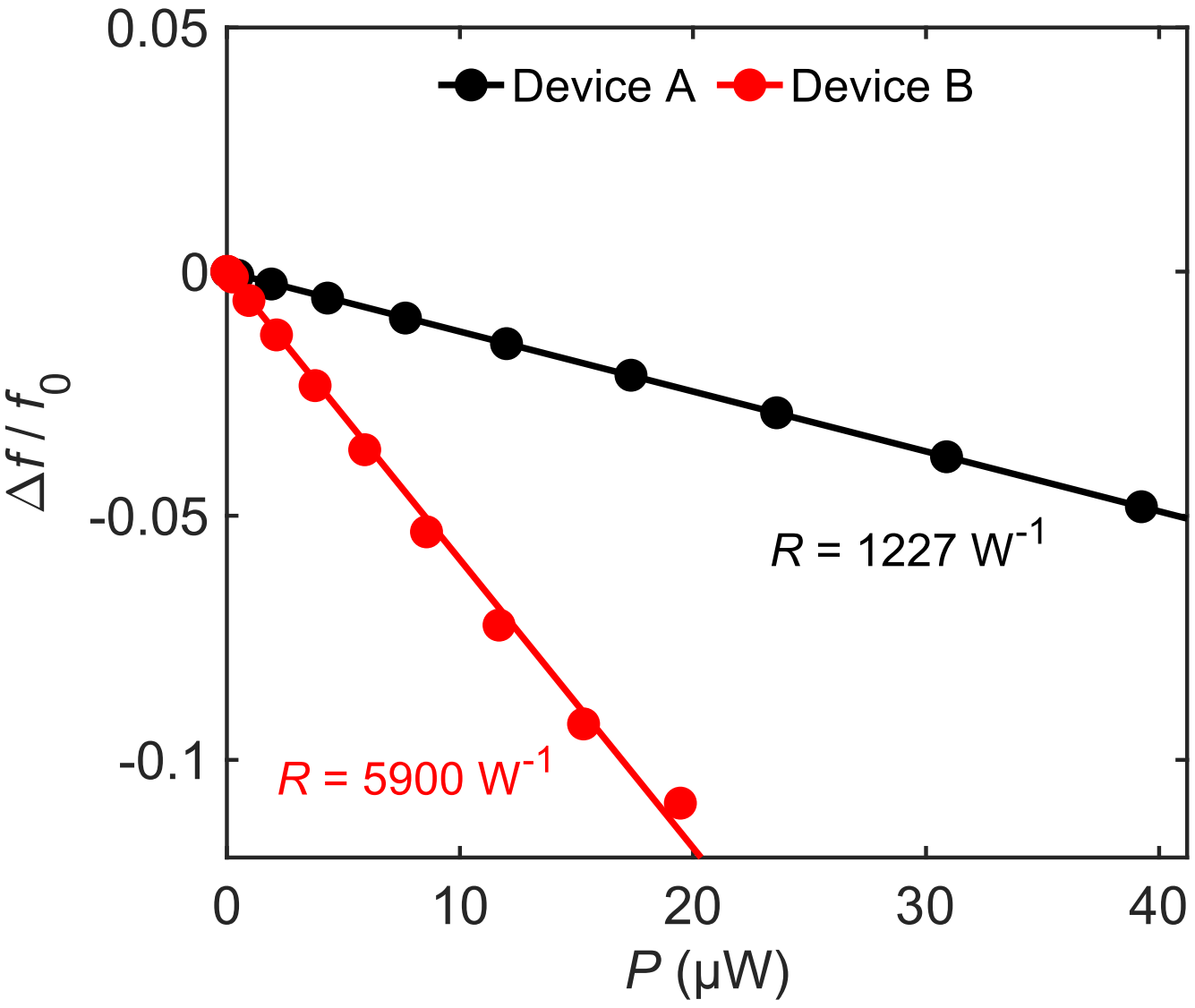

**Fig. 2 Static frequency responsivity.** Fractional resonance-frequency shift versus Joule power dissipated on the suspended beam. Solid lines show linear fits.

We next tracked the resonance frequency while periodically switching the electrical heating on and off. We used a 10-kHz PLL tracking bandwidth to resolve the thermal relaxation with minimal influence from the tracking loop. During repeated 10-Hz heating cycles, the resonance frequency of device B shifts downward when the heater is on and recovers toward $f_0$ after switch-off (Fig. 3a). Single-exponential fits to the recovery traces in Fig. 3b,c yield thermal time constants of 0.34 ms for device A and 2.8 ms for device B. The thermal time constant, $\tau_{\mathrm{th}}$, is the time for the remaining frequency offset from $f_0$ to decay to $\frac{1}{\mathrm{e}}$ of its initial magnitude. Device A thus relaxes approximately 8.2 times faster than device B, on a sub-millisecond timescale.

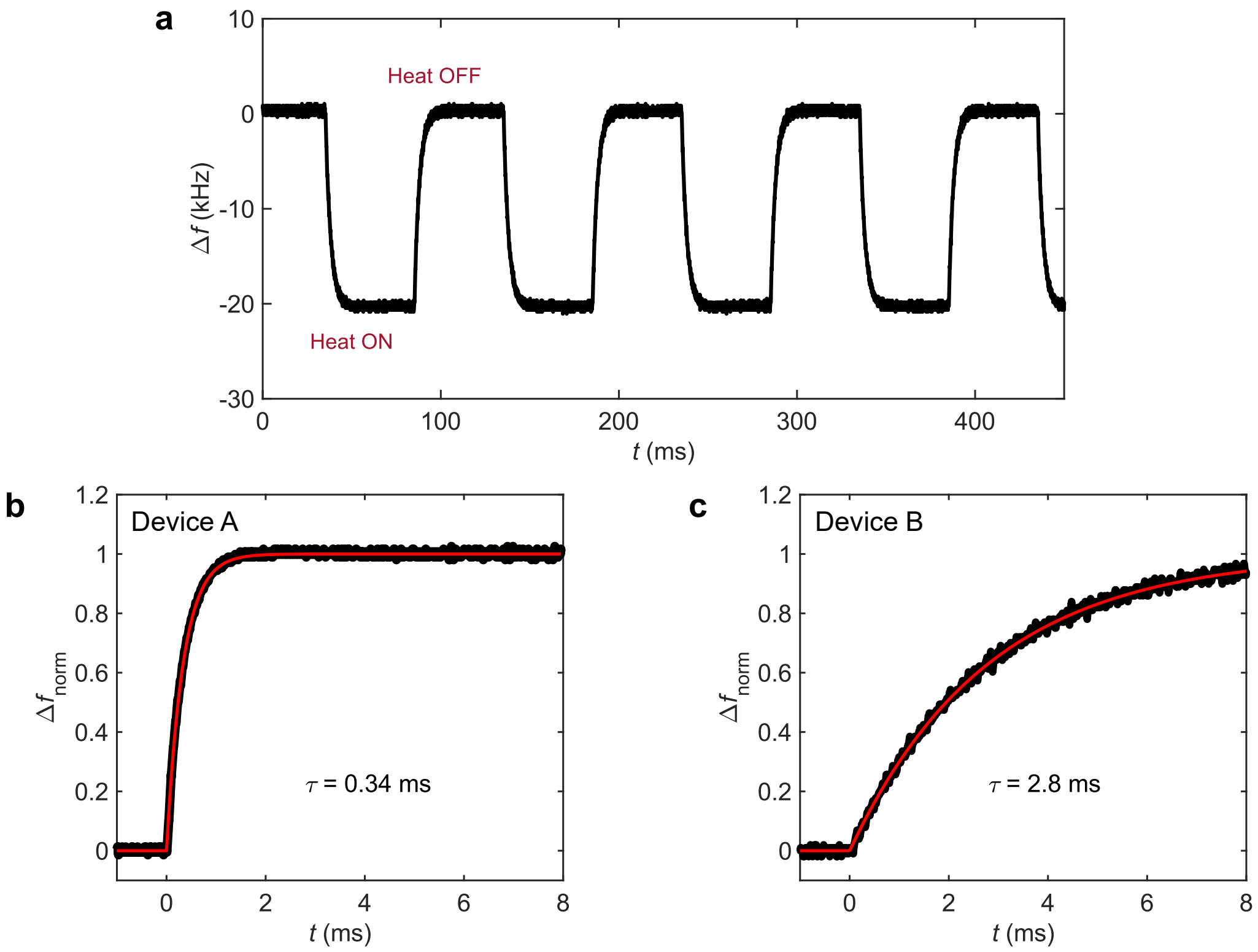

**Fig. 3 Thermal relaxation after heater switch-off.** **a** Frequency shift of B over repeated 10-Hz heating cycles. **b,c** Normalized frequency shift as a function of time for devices A and B, showing thermal time constants of 0.34 ms and 2.8 ms, respectively. The red curves show single-exponential fits to the measured data. The PLL tracking bandwidth was set to 10 kHz.

## Heat conduction through the metal layout

The larger static response of device B and the faster cooling of device A suggest that the two layouts differ in how efficiently heat reaches the supports. Heat flows primarily along the beam, and the small cross-section and low thermal conductivity of SiN[27] make this flow sensitive to the metal paths. The Au leads extend from the supports toward the beam center, leaving a gap of approximately 32 µm (Fig. 1c). These highly conductive leads reduce the temperature rise per unit power while accelerating cooling. In device B, the central Au reflector redistributes heat locally without forming a continuous Au path to the supports. Heat reaches the anchors through the SiN/NiCr beam. The larger temperature rise gives a greater reduction in tensile stress and resonance frequency, accompanied by slower thermal relaxation.

We used a two-dimensional electrothermal model of the patterned metal layers and distributed Joule heating to quantify this difference. The temperature maps in Fig. 4a,b show that the temperature rise is concentrated near the beam center in device A and extends over more of the beam in device B.

Device B also has a higher centerline temperature rise per unit heating power (Fig. 4d). For the same heating power, its calculated mean beam temperature rise is 4.3–5.4 times that in device A, consistent with the measured responsivity ratio of 4.8. The SiN/NiCr thermal conductivities are calibrated using the measured time constant of device B and then held fixed for both layouts.

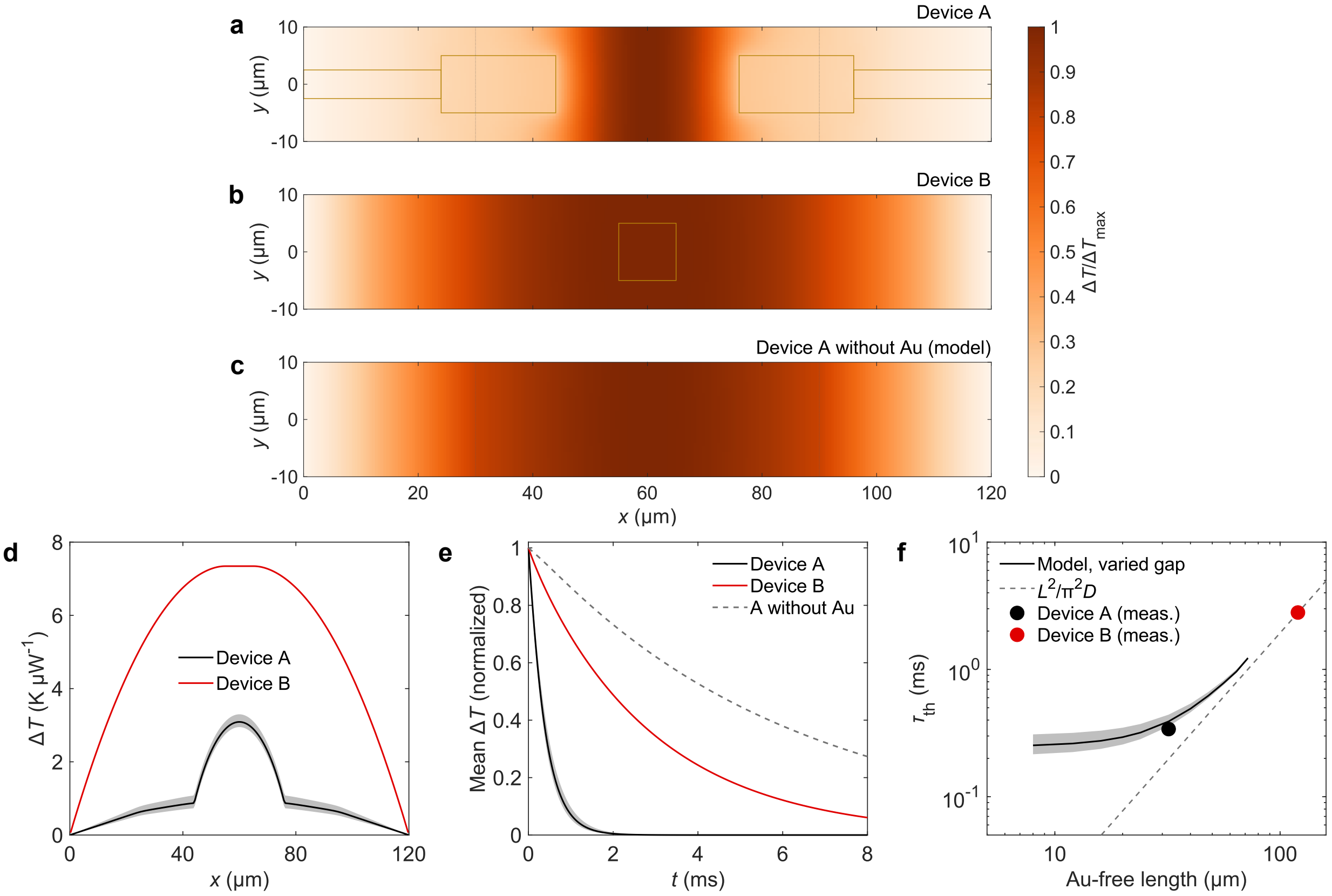

**Fig. 4 Electrothermal model of the two metal layouts.** **a–c** Steady-state temperature-rise maps normalized to the maximum in each panel. Au outlines and NiCr edges indicate the metal layout. Panel c shows the numerical control with Au removed from A and its heat source held fixed. **d** Centerline temperature rise per microwatt dissipated on the beam. **e** Normalized mean temperature rise during cooling. **f** Calculated thermal time constants for the pad-gap series and measured values for A and B. For B, which has no Au path to the anchors, the Au-free length is the full beam length. The dashed line is the axial diffusion limit. Solid curves and maps use $k_{Au}$ = 125 W $m^{-1}$ $K^{-1}$. Shading spans the 100–150 W $m^{-1}$ $K^{-1}$ parameter sweep.

To isolate the role of the suspended Au leads, we removed the Au layers from the model of device A while retaining its NiCr pattern and Joule-heating distribution. The calculated temperature rise then extends over more of the beam (Fig. 4c). Single-exponential fits to the simulated cooling transients in Fig. 4e give thermal time constants of 0.40 ms for device A and 2.81 ms for device B, close to the measured values. Removing Au from the model of device A increases its time constant to 6.2 ms and reduces its effective thermal conductance by a factor of approximately 17. With its NiCr pattern alone, the modeled beam would therefore cool more slowly than device B. Together with the calculated temperature contrast, this result identifies heat removal through the suspended Au leads as the origin of the observed sub-millisecond response.

We also varied the gap between the suspended Au pads in the model. For gaps larger than about 40 µm, the calculated thermal time constant increases nearly as the square of the Au-free length and approaches the diffusion limit $L^2/(\pi^2 D)$, where $L$ is the Au-free length and $D$ is the thermal diffusivity of the SiN/NiCr beam. The measured value for device B lies on this line. For smaller gaps, the thermal time constant levels off at 0.2–0.3 ms, where the thermal conductance of the narrow Au leads limits heat removal. Device A, with a 32-µm pad gap, lies near the crossover between these two regimes (Fig. 4f).

## Frequency-dependent sensitivity

We recorded resonance-frequency fluctuations of both devices at PLL closed-loop tracking bandwidths of 500 and 1000 Hz. The frequency-noise amplitude spectral density $n_{\mathrm{f}}$ decreases with increasing Fourier frequency and is lower at the 500-Hz PLL setting (Fig. 5a). For device B at a tracking bandwidth of 500 Hz, the frequency noise floor is approximately 1 mHz/$\sqrt{\mathrm{Hz}}$, comparable in magnitude to that reported for SOI MEMS beam bolometers[8]. Detector sensitivity is evaluated below using the noise and response measured at each PLL setting.

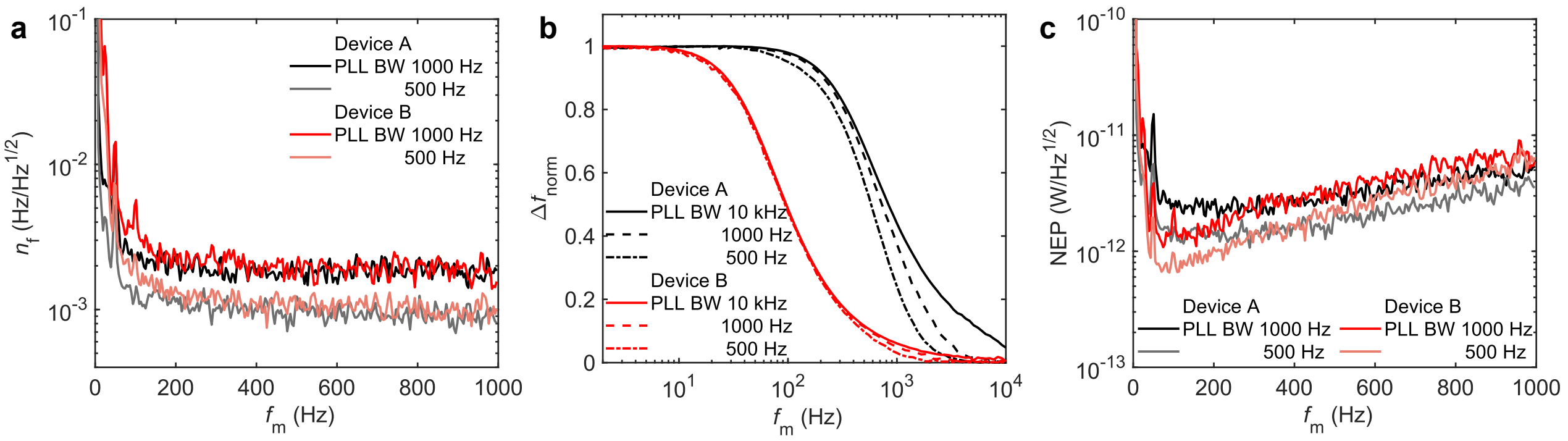

**Fig. 5 Frequency noise, dynamic response and electrical NEP.** **a** One-sided frequency-noise spectra at two PLL bandwidths. **b** Frequency-shift amplitudes normalized to their low-frequency values. The 10-kHz PLL traces reach $1/\sqrt{2}$ of their low-frequency amplitudes (−3 dB) at approximately 470 Hz for A and 56 Hz for B. **c** Electrical NEP obtained with noise and response at the same PLL bandwidth.

We measured the frequency-shift amplitude under AC-modulated Joule heating at the same PLL tracking bandwidths. The normalized response $H(f_{\mathrm{m}})$ is the measured amplitude divided by its low-frequency value, where $f_{\mathrm{m}}$ is the heating-modulation frequency. A separate measurement at a PLL tracking bandwidth of 10 kHz minimizes PLL attenuation and provides a reference for the thermal response. The 10-kHz traces in Fig. 5b reach −3 dB at approximately 470 Hz for device A and 56 Hz for device B, in agreement with the values of $1/(2\pi\tau_{\mathrm{th}})$, 468 and 57 Hz, obtained from the time-domain relaxation. At the 500- and 1000-Hz settings, the measured response contains both thermal relaxation and PLL tracking dynamics. The thermal time constant characterizes the device's heat relaxation, whereas the PLL setting determines how that response is tracked.

We obtained the electrical NEP in Fig. 5c by dividing the frequency-noise amplitude spectral density by the frequency-dependent power responsivity, using noise and response measured at the same PLL setting (Methods). This calculation includes the effects of the closed-loop readout on both signal and noise. At a PLL tracking bandwidth of 500 Hz, the representative electrical NEPs, taken in the low-noise region near a modulation frequency of 120 Hz, are 1.3 and 0.71 $\mathrm{pW}/\sqrt{\mathrm{Hz}}$ for devices A and B, respectively. These NEPs are lower than those reported for GaAs and SOI MEMS beam bolometers[5, 8]. Device B, which is more thermally isolated, has the lower NEP.

The frequency-dependent NEP defines the usable detection range. At the 500-Hz PLL setting, both devices retain electrical NEPs below 10 $\mathrm{pW}/\sqrt{\mathrm{Hz}}$ at modulation frequencies near 1 kHz, the upper end of the measured range, which lies above the thermal −3 dB bandwidths of both devices (468 and 57 Hz). Device A thus combines picowatt electrical sensitivity with a 0.34-ms thermal time constant.

## Broadband optical detection

We used device A as the detector in an FTIR spectrometer to test the spectral coverage of the sub-millisecond bolometer. To estimate the incident-power optical NEP from the electrical calibration, we separately measured the transmittance and reflectance of a NiCr/SiN/Si reference structure with the same 20-nm NiCr thickness as the beam absorbers. Its absorptance, calculated as $1 - T - R$ from the transmittance $T$ and reflectance $R$, is approximately 20% over much of the measured THz range (Fig. 6a). Away from the substrate absorption feature discussed below, absorption by high-resistivity Si and the ultrathin SiN layer is small in the THz range considered here, so NiCr is the principal absorber. With an assumed absorptance of 0.20 and equivalent frequency response per watt of Joule heating in the suspended beam and absorbed optical power, the electrical NEPs of 1.3 and 0.71 $pW/\sqrt{Hz}$ correspond to estimated incident-power optical NEPs of approximately 6.5 $pW/\sqrt{Hz}$ for device A and 3.6 $pW/\sqrt{Hz}$ for device B.

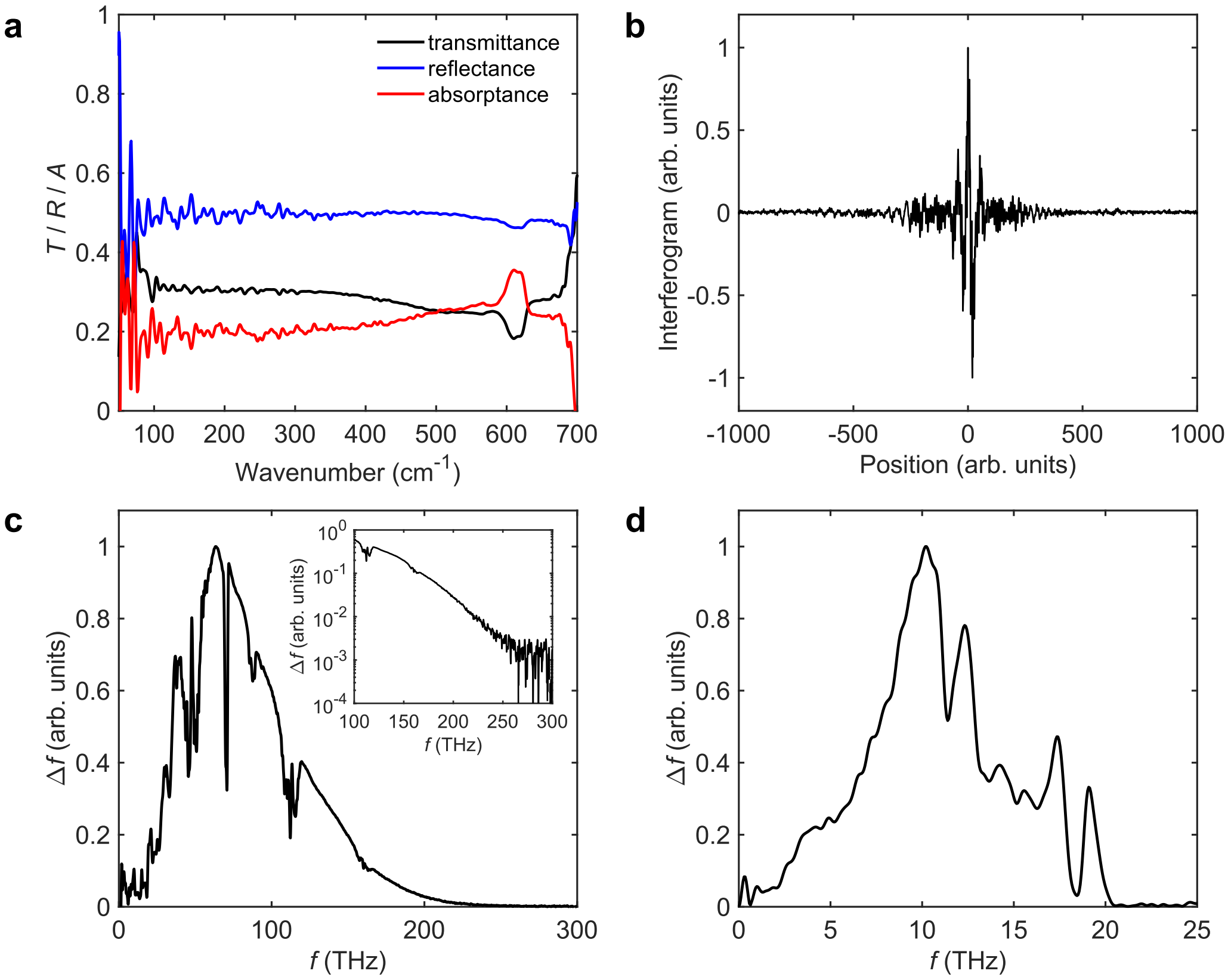

**Fig. 6 Direct optical detection with device A. a** Transmittance, reflectance and absorptance of a 20-nm NiCr/SiN/Si reference stack. **b** Far-IR interferogram measured with the suspended, NiCr-coated beam. **c,d** Mid-IR and far-IR spectra of A (NEMS). The inset in c shows the high-frequency portion of the spectrum (100–300 THz) on a logarithmic vertical scale. The NEMS traces are normalized to their peak amplitudes.

We recorded the resonance-frequency shift of device A as a function of interferometer position to obtain the far-infrared interferogram (Fig. 6b). We Fourier transformed the interferograms and normalized each spectrum to its own peak amplitude.

Together, the mid- and far-infrared spectra in Fig. 6c,d show that the same sub-millisecond bolometer detects radiation from the THz band through the mid-infrared and into the near-infrared. The far-infrared measurement resolves a signal from approximately 1 to 20 THz, including the 5–10

THz interval affected by substrate phonon absorption in GaAs MEMS bolometers[28]. In the mid-infrared scan, the signal remains resolved up to approximately 260 THz (1.15 µm).

The reduction in the far-infrared NEMS response near 18 THz is close to the two-phonon absorption band of crystalline Si around 610 $cm^{-1}$ (18.3 THz)[29, 30], suggesting absorption along the Si optical path, including the lens and substrate. More generally, the measured spectra combine the bolometer response with the spectral characteristics of the FTIR source, beam splitter, window, Si optical components and atmospheric transmission. The different optical configurations used for the two spectral ranges therefore contribute to their measured profiles. The observed spectral coverage is consistent with broadband absorption by the NiCr film.

## Discussion

We demonstrate uncooled SiN NEMS THz bolometers that combine picowatt electrical sensitivity, sub-millisecond thermal response and broadband optical detection at room temperature. Device A, with Au leads extending onto the suspended beam, has a representative electrical NEP of 1.3 pW/√Hz and a thermal time constant of 0.34 ms. Device B, with Au contacts confined to the supports, has 0.71 pW/√Hz and 2.8 ms. FTIR measurements with device A show an optical response from approximately 1 THz to 260 THz, spanning the THz, mid-infrared and near-infrared ranges.

The comparison of the two devices shows that the layout of the metal electrodes can be used to design the detection performance of an ultrathin beam. Because the 50-nm SiN layer has a small cross-section and a low thermal conductivity, the Au film dominates heat conduction wherever it is present, and its connection to the supports determines how heat leaves the beam. In device A, the suspended Au leads carry heat from the central absorber to the supports, so that the beam relaxes 8.2 times faster than device B, while its representative electrical NEP is 1.8 times as high. In device B, heat flows only through the SiN/NiCr beam, which provides greater thermal isolation and the lower NEP. The electrothermal model, calibrated with device B, gives a time constant of 0.40 ms for device A, and removing the Au from this model increases it to 6.2 ms, identifying the suspended leads as the origin of the fast response. The model also provides a design rule: the time constant approaches the diffusion limit $L^2/(\pi^2 D)$ of the Au-free length when the gap between the Au pads is large, and levels off at 0.2–0.3 ms when the gap is small, where the Au leads limit heat removal (Fig. 4f). The metal pattern therefore selects the balance between sensitivity and speed while the dimensions of the SiN beam remain unchanged. The preferred layout also depends on the modulation frequency: at the 500-Hz PLL setting, device B has the lower NEP near 120 Hz and device A has the lower NEP near 800 Hz (Fig. 5c).

Figure 7 compares devices A and B with uncooled thermal detectors for which both the NEP and the thermal time constant are reported. The 0.34-ms thermal time constant of device A falls in the range of fast beam and plate bolometers, and its electrical NEP of 1.3 $pW/\sqrt{Hz}$ is comparable to values reported for high-sensitivity SiN bolometers. SiN string, trampoline and membrane bolometers reach NEPs from below 1 $pW/\sqrt{Hz}$ to about 100 $pW/\sqrt{Hz}$, with thermal time constants from milliseconds to hundreds of milliseconds[11–14, 16, 17, 22, 26]. GaAs and Si beam bolometers[5, 8, 9] and AlN plate bolometers[31, 32] respond within about 0.5 ms, with NEPs from tens of $pW/\sqrt{Hz}$ to tens of $nW/\sqrt{Hz}$. A Golay cell, a conventional uncooled thermal detector, has an NEP of approximately 140 $pW/\sqrt{Hz}$ and a response time of 30 ms[33]. Compared with the SOI beam bolometer characterized with the same electrical calibration, which has a responsivity of 149 $W^{-1}$, a minimum NEP of approximately 36 $pW/\sqrt{Hz}$ and a thermal time constant of 88 μs[8], devices A and B have 8.2 and 40 times the responsivity, and their electrical NEPs are lower by factors of 28 and 50, respectively.

These results establish metal heat-conduction paths as a design parameter for nanomechanical bolometers, through which the balance between sensitivity and speed can be chosen for each application by a lithographic pattern alone. Combined with broadband absorption and room-temperature operation, our ultrathin SiN bolometers offer a route to uncooled detectors that are both fast and sensitive for THz spectroscopy and imaging.

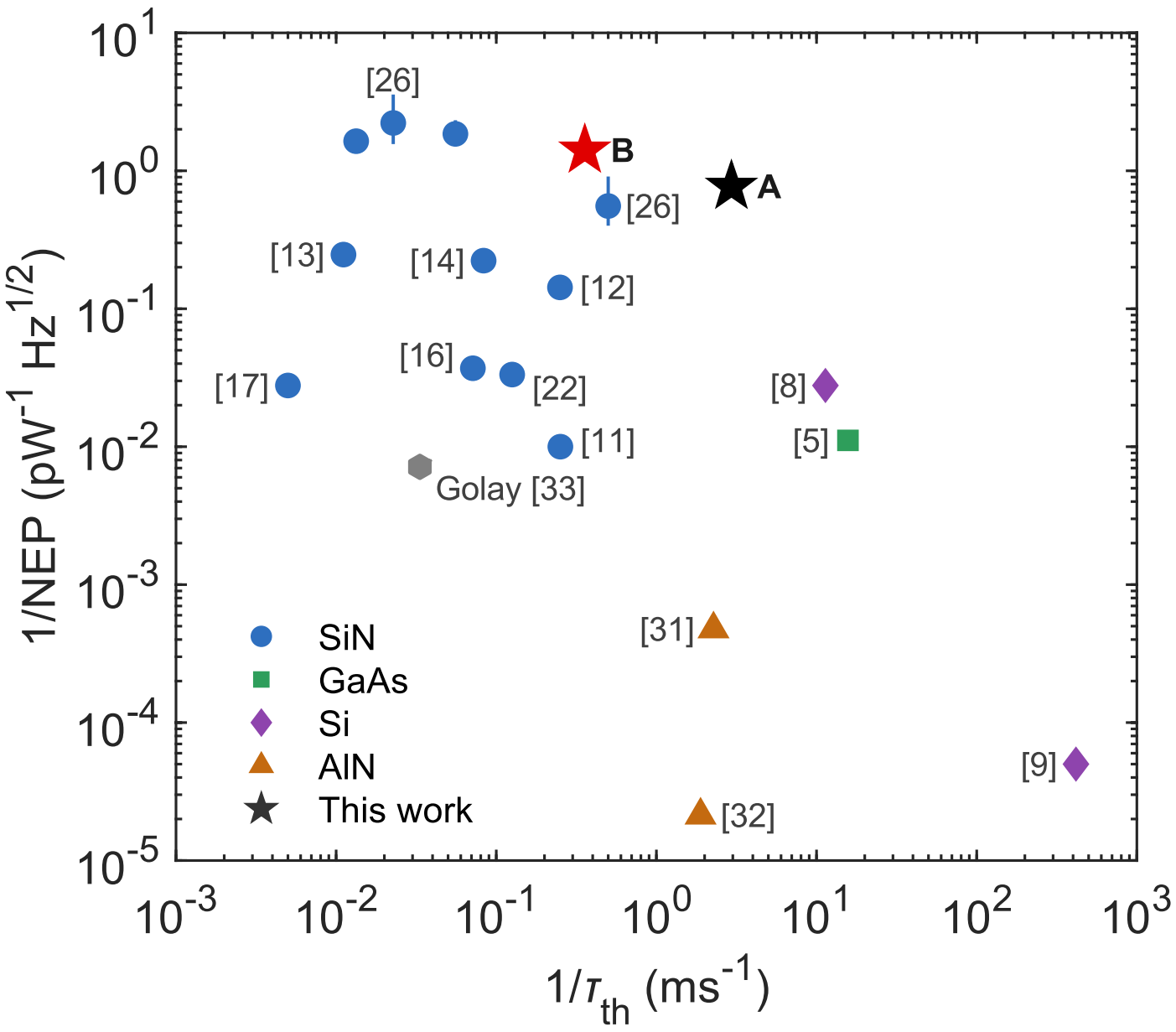

**Fig. 7 Speed and sensitivity of uncooled thermal detectors.** The horizontal axis is the reciprocal thermal time constant ($ms^{-1}$) and the vertical axis is inverse NEP ($\sqrt{}$Hz/pW). Faster response and higher sensitivity lie toward the upper right.

# Materials and methods

## Device fabrication and frequency readout

We deposited low-stress SiN by plasma-enhanced chemical vapor deposition on high-resistivity (100) silicon. A patterned 20-nm NiCr film formed the absorber and heater, and 30-nm Au provided electrical contacts and reflective areas for displacement readout. We defined the beams by photolithography and reactive ion etching and released them by anisotropic silicon wet etching. Both layouts used the same 120 × 20 µm SiN beam dimensions and nominal 50-nm SiN thickness.

We mounted each chip on a piezoelectric actuator and tracked the resonance frequency with an LDV and a lock-in amplifier with an integrated PLL. All device measurements were performed at room temperature under vacuum (approximately $10^{-4}$ Torr). The piezoelectric drive and the NiCr heater had independent electrical connections. We applied a DC voltage for steady heating and superimposed a small AC voltage through a bias tee for modulated heating.

## Power calibration, thermal relaxation and modeling

We calculated terminal power from the applied DC voltage and the measured two-terminal resistance. The power dissipated on the suspended beam was $P = \frac{\alpha {V_{\mathrm{DC}}}^2}{R_{\mathrm{NiCr}}}$. For device A, the heater lies entirely on the beam and we used $\alpha = 1$ with negligible contact and Au resistance. For device B, the modeled current distribution gives $\alpha \approx 0.83$ because part of the NiCr lies on the supports. We extracted $R$ from the magnitude of the slope of fractional frequency shift versus $P$. For the thermal time constant, we fitted the heater-off frequency recovery to a single-exponential function using a 10-kHz PLL bandwidth.

The two-dimensional model solves for the electrical current in the patterned heater and uses the local Joule dissipation as a heat source. The layers contribute in parallel to the in-plane sheet conductance and add to the areal heat capacity. We fitted effective SiN and NiCr thermal properties to the cooling of device B, held them fixed for device A, and varied the Au thermal conductivity from 100 to 150 W $m^{-1}$ $K^{-1}$. In the calculation with Au removed from device A, we retained its original heating profile.

## Frequency noise and electrical NEP

We recorded the one-sided frequency-noise amplitude spectral density $n_{\mathrm{f}}$ and measured the response to modulated heating at PLL tracking bandwidths of 500 and 1000 Hz. The DC heating powers dissipated on the suspended beams were 16.1 µW for device A and 8.5 µW for device B. For each PLL setting we divided the modulated frequency-shift amplitude by its low-frequency value to obtain $|H(f_{\mathrm{m}})|$. A separate measurement at a 10-kHz tracking bandwidth resolved the thermal roll-off.

At each modulation frequency $f_{\mathrm{m}}$, we derived electrical NEP from the noise and response measured with the same tracking bandwidth,

$$\mathrm{NEP}_{\mathrm{elec}}(f_{\mathrm{m}}) = \frac{n_{\mathrm{f}}(f_{\mathrm{m}})}{f_0 R |H(f_{\mathrm{m}})|}$$

where $f_0 R$ is the low-frequency power responsivity in Hz/W. The noise spectrum is evaluated at the Fourier frequency corresponding to $f_{\mathrm{m}}$. This definition accounts for the effect of the tracking loop on both signal and noise.

### Optical measurements

We mounted device A on a hyperhemispherical Si lens and recorded its resonance-frequency shift during FTIR scans at a 500-Hz PLL bandwidth. We Fourier transformed the frequency-shift interferogram to obtain the NEMS spectrum. The plotted NEMS spectra were normalized to their peak amplitudes. The far-IR NEMS spectrum was corrected for the frequency-dependent detector response. The mid-IR NEMS spectrum retains this attenuation. We measured transmittance and reflectance separately on a 20-nm NiCr/SiN/Si reference stack.

## Data availability

The data that support the findings of this study are available from the corresponding author upon reasonable request.

## Acknowledgements

We thank Prof. Hiromasa Shimizu, Dr. Isao Morohashi, Dr. Akira Kojima, and Prof. Nobuyoshi Koshida for support in device fabrication. We also acknowledge support from the NICT Advanced ICT Device R&D Promotion Center in device fabrication and characterization. This work is supported in part by the A-STEP Program from the Japan Science and Technology Agency (JST), Grant Number JPMJTR23R2, JSPS KAKENHI Grant Numbers 24K00937 and 26K22460, the JSPS Bilateral Program, Grant Number JPJSBP120265703, and Grant from Murata Science and Education Foundation. H.L. acknowledges the National Natural Science Foundation of China (62325509 and 62235019) and Chinese Academy of Sciences (PTYQ2026YZ0050 and YSBR-069).

## Author contributions

Ya Zhang: conceptualization, experimental design, manuscript writing and funding acquisition. Yuto Amano: device fabrication, experimental measurements, data curation and manuscript writing. All authors participated in the discussions and reviewed the manuscript.

## Competing interests

The authors declare no competing interests.